\documentclass[aps,prc,twocolumn,superscriptaddress,showkeys,nofootinbib,floatfix]{revtex4-1}
\usepackage[utf8]{inputenc}

\usepackage{graphicx,color}
\usepackage{amsmath,amssymb,amsfonts}
\usepackage{xspace}	
\usepackage{ulem}

\usepackage{url}

\usepackage{xurl} 

\usepackage{comment}

\usepackage{bm}

\usepackage{lineno}

\begin{document}
\title{Nuclear and High Energy Physics (NHEP) Research introduce to Undergraduate Students using a low-cost detector
}

\author{Abhinav Poudel} 
\affiliation{Department of Physics, Morgan State University, Baltimore, MD 21251}
\author{Clive Simpson} 
\affiliation{Department of Physics, Morgan State University, Baltimore, MD 21251}

\author{Daniel Richford} 
\affiliation{Department of Mathematics and Science, United States Merchant Marine Academy, Kings Point, NY 11024}

\author{Janelle Darden} 
\affiliation{Department of Physics, Morgan State University, Baltimore, MD 21251}
\author{Jannatul Uddin} 
\affiliation{Department of Physics, Morgan State University, Baltimore, MD 21251}
\author{Jestina Smith} 
\affiliation{Department of Physics, Morgan State University, Baltimore, MD 21251}
\author{Julien Ngando} 
\affiliation{Department of Physics, Morgan State University, Baltimore, MD 21251}
\author{Rosie Reynolds} 
\affiliation{Department of Physics, Morgan State University, Baltimore, MD 21251}
\author{Stacyann Nelson} 
\email{stacyann.nelson@morgan.edu}
\thanks{Corresponding author}
\affiliation{Department of Physics, Morgan State University, Baltimore, MD 21251}




\medskip


\begin{abstract}
Research in nuclear and high-energy physics (NHEP) at times involves large-scale and expensive experiments, which may limit opportunities for undergraduates across a wide range of disciplines. Cosmic rays are naturally occurring high-energy particles that are readily accessible, free, and can serve as a low-cost alternative to introducing students to NHEP. In this study, a cost-effective and user-friendly muon detection device,UKRAA PicoMuon detector was used.  This device provides hands-on and real-time data collection while leveraging open-source analysis tools compatible with standard NHEP software.  The students obtained experience in data analysis and detector technology comparable to that within large-scale NHEP experiments, such as at the Relativistic Heavy Ion Collider (RHIC), and the Large Hadron Collider (LHC) which enhances their learning in high-energy physics.
\end{abstract}

\maketitle
\section{Introduction} \label{sec:intro}
Cosmic-ray muons are high-energy particles that are produced in abundance in the upper atmosphere. Charged protons, neutrons, and light atomic nuclei, called primary cosmic rays, strike the atmosphere and cause showers of new particles to be produced. Sufficient quantities make it to sea-level to allow scintillation detectors (even small ones) to record them continuously: muons, for example, are found at the surface at approximately one per second per square centimeter. As such, they are readily available, making them an attractive teaching tool to be used with bench-top apparatus to study the underlying principles of high-energy experimental physics, providing signals that students can measure directly at the ground level.\cite{Grieder2001, Muhry2002, Goldader2010, Goldman2020, Lincoln2023}. 
Previously available classroom projects have demonstrated that low-cost cosmic-ray detectors can facilitate useful measurements, ranging in difficulty and complexity from straightforward counting exercises to studies of altitude and overburden \cite{Goldader2010, Goldman2020, Lincoln2023, PicoMuonGitHub}. The challenge in most introductory or mixed courses is not physics but the start-up overhead: detector construction, electronics troubleshooting, and software installation that absorb the time available for interpretation. Therefore, a suitable platform is needed to balance a plug-and-play mode of working while still leaving students enough analytical work to make the laboratory intellectually authentic and a meaningful educational experience.

For this study, the implementation was completed using the UKRAA PicoMuon. It integrates a Raspberry Pi Pico with a real-time clock for event acquisition and event timestamping, \cite{PicoMuonStore, PicoMuonGitHub}. Simultaneously, an open-source pipeline handles data over USB, and the raw hits are stored in text files along with generating and storing plots. Each raw hit is categorized based on internal sub-module activation, relative and clock-based timing, along with environmental data from on-board sensors. 
This ease of use and native panoply of data allow students to conduct local data analysis, geographically dispersed comparisons using multiple modules, and cross-reference with astro and geophysical databases.

\section{Detector and Data Overview} \label{sec:detector}

\begin{figure}
\centering
\includegraphics[width=1\linewidth]{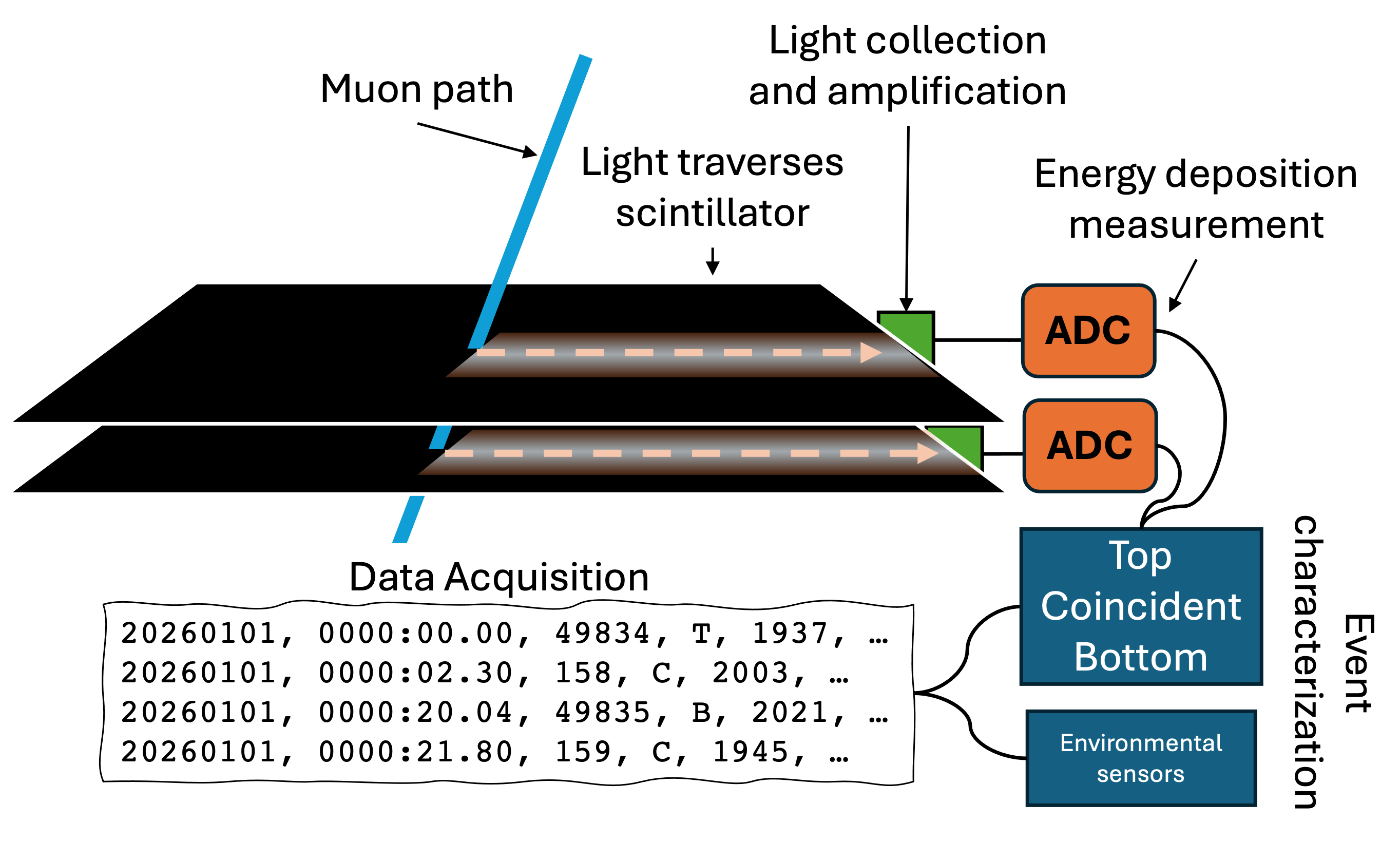}
\caption{Process-focused schematic of the detector, showing the process of energy deposition by a charged particle, the characterization scheme for the event, the conversion of that energy into a machine-readable signal, and the resulting data structure. The detector assigns index numbers to events based on their characterization (shown in the third column in the table) for ease of use.}
\label{fig:detector_setup.png}
\end{figure}

The PicoMuon is a version of the MIT open-source Cosmic Watch muon detector with two scintillator detectors stacked vertically\cite{PicoMuonStore} (see Fig. \ref{fig:detector_setup.png}). It has a standalone data acquisition (DAQ) system with a Micro-USB connection that is piped to a Raspberry Pi 4 or 5 as the secondary processing node 

The detector is housed on the ground floor of Calloway Hall at Morgan State University. An initial, baseline run was collected over two months in late 2025, and then returned to operation in early 2026 in the same location.  Data were collected daily, with students present for about thirty minutes to participate in the process, observing first-hand how statistics accumulate in real time. The recorded data were stored in text files containing event-by-event fields, including the date and time of the event (``RawDateTime''), which scintillator panel was activated (``RawPosition''), an ordinal counter (``RawCount''), and the energy the charged particle transferred to the scintillator (``RawADC'').\footnote{The energy information is recorded as the integer output of an analog-to-digital converter, and lacks an internal calibration.} 

\begin{figure}
\centering
\includegraphics[width=1\linewidth]{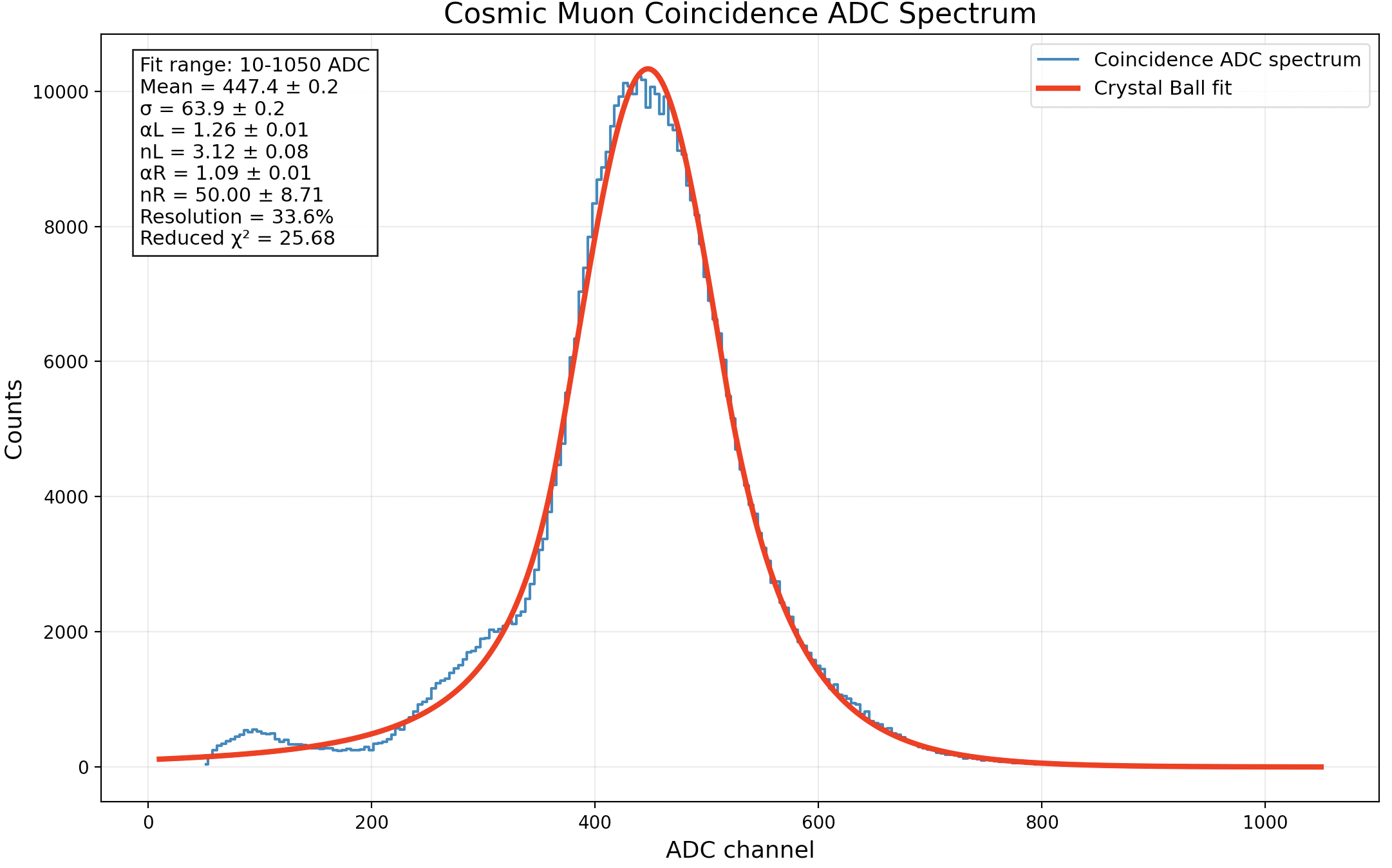}
\caption{A RawADC spectrum from coincident scintillator hits, prepared by a student. This plot shows a representative example of a coincident RawADC spectrum (taken for a month). The fit is a Double Crystal Ball whose range is unlimited. The student chose to highlight the fit function's activity along the $x$-axis.}
\label{fig:ADC_Muon_long_range} 
\end{figure}

In order to keep the focus on nuclear physics,  students were not required to produce much custom programming, because UKRAA provided a suite of code that handled routine acquisition and overnight processing. As students began to understand and gain more knowledge, they started writing short ROOT macros\cite{Brun1997}, and Python programs to read in the text file, loop over and filter on RawPosition = ``C'' for coincidence events, and produce a RawADC plots, together with a rebinned time series of RawCount. They also fit the data with a Double Crystal Ball function, as shown in red in 
Fig. \ref{fig:ADC_Muon_long_range}.
Further analysis practices, such as removal of electronics-noise background, were also accomplished using ROOT. 

This development of student tasks maintained their scientific focus instead of software engineering. However, as students progressed towards data analysis, they gained experience in beginner programming, reading file input/output; variable selection and processing; plotting and visualization; and simple fitting and regression.

\section{Student Results and Observed Learning} \label{sec:student_results_learning}
The implementation involved observational assessment rather than rubric assessment. Three repeated student products, such as a rebinned RawCount plot with an uncertainty estimate, a coincidence-filtered RawADC histogram with a fitted peak, and a brief written interpretation of whether an environmental trend was or was not substantiated by the available data, were evidence of learning. These artifacts provided instructors with a direct means of assessing the level of conceptual mastery and technical prowess.

\begin{figure}
\centering
\includegraphics[width=\linewidth]{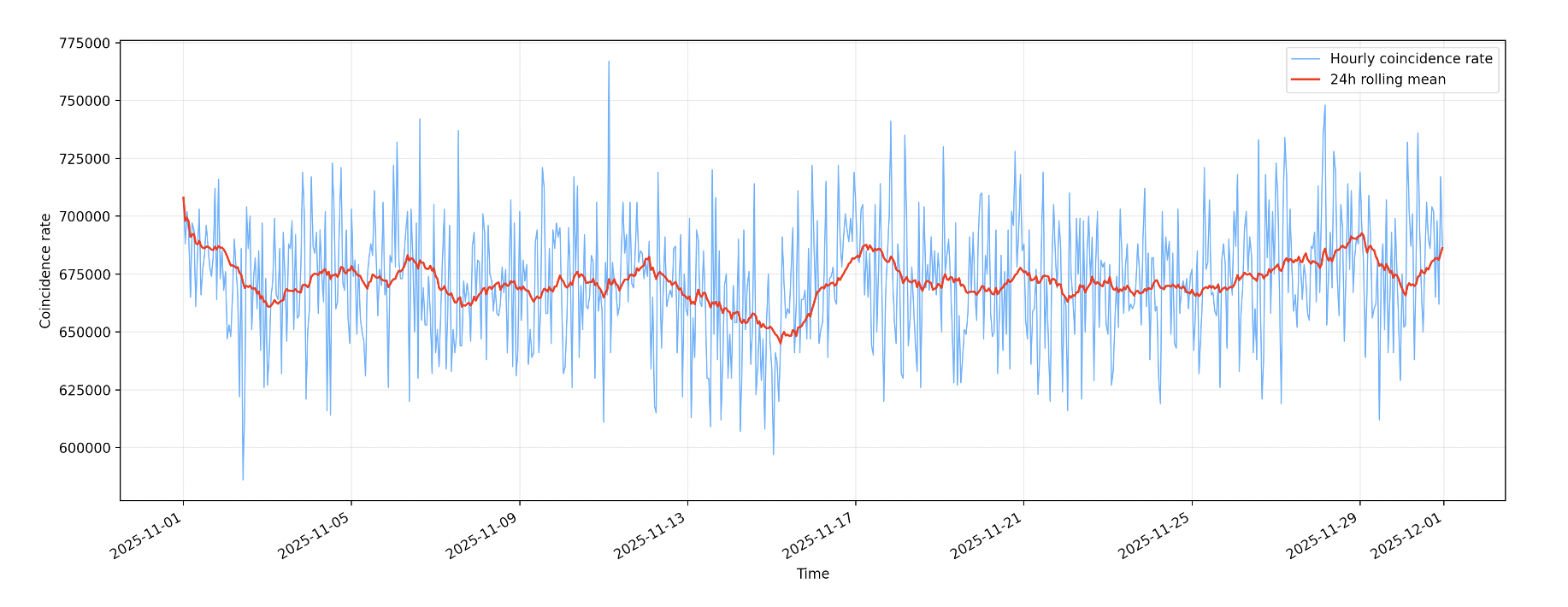}
\caption{The coincidence rate spectrum.}
\label{fig:Hourly_rate}
\end{figure}

The rate versus time graph (see Fig. \ref{fig:Hourly_rate}) was the first repetitive finding in this study. The mean muon rate was approximately constant, and the deviations were as much as one would expect of a counting experiment when RawCount values were binned into fixed bins in time. When N counts are recorded in a bin, the standard Poisson estimate of the uncertainty is
\begin{equation}
    \label{eq:poisson}
    \sigma_N = \sqrt{N}\
\end{equation}
and the corresponding uncertainty in the rate 
\begin{equation}
    \label{eq:rate_unc}
    r = \frac{N}{\Delta t} \ 
\end{equation}
\begin{equation}
    \label{eq:result_rate_unc}
    \sigma_r^2 = \left(\frac{N}{\Delta t}\right)^2 \left[ \left(\frac{\sigma_N}{N}\right)^2 + \left(\frac{\sigma_{\Delta t}}{\Delta t}\right)^2\right]
\end{equation}
\begin{equation}
\label{eq:sigma_result}
\sigma_r = \frac{N}{\Delta t} \sqrt{\left(\frac{\sigma_N}{N}\right)^2 + \left(\frac{\sigma_{\Delta t}}{\Delta t}\right)^2}
\end{equation}

\begin{equation}
\label{eq:sigma_result}
\sigma_r = r\sqrt{\left(\frac{\sigma_N}{N}\right)^2 + \left(\frac{\sigma_{\Delta t}}{\Delta t}\right)^2}
\end{equation}
The students observed fluctuations in the time series consistent with the Poisson estimates. Students were able to discover that the detector followed an expected random counting, and before interpreting it for a physical trend, the statistical uncertainty needed to be assessed.

The second student-produced result was a deposited-energy spectrum during one of the binned counting periods. In general, students found, without doing background fitting and subtraction, that they could produce a plot approximately following the expected Crystal Ball distribution.\cite{Skwarnicki:1986xj}
Students generally found a broad peak near about 454 ADC channels, with a usual fitted $\sigma=77$ channels. This result provided students with a concrete example of what an energy spectrum means, how ADC channels can temporarily stand in place of conventional units and be used for internal comparisons, and why a fit is useful even when the histogram is noisy. It also provides a number of options students can generate themselves, for logical next steps.\footnote{For example, through the use of external radioactive sources with well-known energies, calibration creates educational experiences with broad nuclear-physics scope for students.}


\section{Data Analysis Pipeline} \label{sec:pipeline}


The students developed analysis pathway was able to import the saved text files to parse the time information of RawDateTime and observations of the coincidence channel (RawPosition = ``C'') in the data file. This initial look produced Fig. \ref{fig:Hourly_rate}. The blue lines in Fig. \ref{fig:Hourly_rate} represent the measured muon rate for each hour, which follows the equation
\begin{equation}
    \label{eq:coincidence_rate}
    \text{Coincidence Rate} = \frac{\text{Counts}}{\text{Time in minutes}}
\end{equation}

The plot provides students with a general idea of statistical fluctuations, further explored above in Section \ref{sec:student_results_learning}. The rolling mean, represented by the red curve, remained relatively stable over the entire run period. 

Students then generated histograms of the RawADC energy distribution, as shown in Fig. \ref{fig:ADC_Muon_long_range}. 
They then rebinned the counts in time using RawCount and RawDateTime and compared the measured scatter with equations \ref{eq:poisson} and \ref{eq:rate_unc} to determine the influence of bin-size on the energy deposition distribution.

The students then improved their technical skills by extending the same workflow to include distributions for pressure (``RawPicoPres'') and temperature (``RawPicoTemp'') variations. The natural question students proposed, assessing it as being of great importance, was:  ``Is there any environmental influence on the data other than the statistical noise?'' Future analysis steps for students would be (1) to isolate the statistical noise above the hardware/electronics noise; (2) assess the influence of the environment on the statistical noise; and (3) to see if those same factors also influence the energy-distribution fit. 

The order of this pipeline was useful because each step worked on the same initial text file, and there were very few variables. The recursive import, selection, plotting, fitting, and interpretation operations allowed students to transition the large raw data file to a set of graphs. Because the acquisition and base processing scripts were already available on GitHub, \cite {PicoMuonGitHub}, students were able to start with working code and generate their own plots. This structure was significant, enabling beginners to succeed quickly while more advanced students moved at a faster pace to adjusting bin widths, making fits, and looking at other event choices. The structure of the inquiry also lends itself to student self-direction, because ``the next step'' can be presented as adding consideration of one new variable, and attempting to assess its importance.

\section{Student Learning outcomes} \label{sec:student_learning_outcomes}

Students were able to gain experiential and conceptual learning by facing randomness. The random fluctuations counted, as opposed to merely being a minor adjustment in the solution of the problem. They had to develop an understanding of how to assess and contextualize the influence of these fluctuations on their results.

Students also noted that a muon detector never reports muons per second but reports pulses, whose analysis relies on coincidence logic, thresholding, and detector geometry. Students understood the geometrical and physical scope of the detector, and how it could be generalized in comparison to other detectors, despite varying locations and setups.

Lastly, the comparison of the environments brought about an experimental habit that would be invaluable much beyond particle physics. Students learned to ask two questions: (1) Do you claim a trend, or ask whether the effect is greater than the usual scatter? and (2) How do you know your trend is statistically significant?

The technical results were also significant in this study. Learners will have approached a real text-based dataset, chosen variables by name, generated histograms and time series plots, and made simple fits. Because the necessary code was not too complicated, new students to ROOT or even to scientific programming were not dismissed. Simultaneously, the tasks were realistic enough that students were expected to decide on the bin size, fit range, and event selection. The most compelling sign of progress was when the students were able to describe why a coincidence-filtered spectrum is different from a single spectrum and were able to provide a statistical rationale instead of an aesthetic rationale for why a time bin should be present.

Another outcome for students is developing judgment during iterative inquiry and an appreciation for the breadth of scientific research. During their workflow (see Sec. \ref{sec:pipeline}), students were presented with choices about how to approach problems and how to assess what influences were significant. Each new variable introduced required non-trivial background understanding, critical thinking, and decision-making to assess its relevance to the experimental data. Each branch of their analysis was connected to a larger root system, and this pipeline highlighted the interconnected structure to students.

\section{Discussion and conclusion}
The PicoMuon platform was practical for teaching for several reasons. The detector has a continuous data output, and the instructors can present both long-baseline and short in-class data. The coincidence channel provides an immediate visual example of background rejection, whereas the open-source software reduces the setup burden sufficiently such that the laboratory can focus on interpretation.

The most frequent challenges experienced by students included, but were not limited to: selecting a sensible bin width, isolating the coincidence channel, selecting an appropriate fitting range, and misinterpreting environmental excursions as nuclear-physics results. These challenges led students to discuss experimental design, uncertainty, and the boundaries of inference.

The data-analysis strategy of this study requires more than one undergraduate semester to achieve this. The range of tasks and perspectives that students must explore, though done in brief and purpose-oriented, goes beyond the introductory. Students will require more time to develop and integrate their understanding of these topics.

A single detector can support demonstrations, short laboratory activities, or outreach sessions, whereas multiple detectors would allow comparisons across locations, shielding conditions, or overburden \cite{Rabosky2025}. The platform also fits naturally with recent calls to broaden access to authentic undergraduate research experiences in physics laboratories \cite{https://doi.org/10.1029/2005SW000204}.

Future extensions could compare the measured spectra with simple simulations, share the code as supplementary material, or connect several detectors into a small network. In its present form, PicoMuon opens the door to NHEP, providing simple data analysis and meaningful statistical reasoning in the introductory laboratory.
The outcome is a low-barrier method for teaching about cosmic muons, counting statistics, detector response, and simple data analysis in the Nuclear and Accelerator Science Research and Education Laboratory (NASRED).


\begin{acknowledgments}
The authors state that no generative-AI tools were used in the preparation of this article.  \\ Special thanks to the UKRAA team for assembling this detector, which we were able to use in our laboratory. This work was supported by the U.S. Department of Energy, Office of Science, Nuclear Physics program under NP Award DE-SC0025740.

\begin{center}\dots\end{center}
\end{acknowledgments}

\bibliographystyle{apacite}
\bibliographystyle{unsrt}
\bibliography{ref}

@article{Lincoln2023,
  author = {Lincoln, Don},
  title = {A Modern View of Cosmic Rays},
  journal = {Physics Teacher},
  year = {2023},
  volume = {61},
  pages = {123--127},
}

@article{Muhry2002,
  author  = {Henry Muhry and Patrick Ritter},
  title   = {Muons in the Classroom},
  journal = {The Physics Teacher},
  volume  = {40},
  number  = {5},
  pages   = {294--300},
  year    = {2002},
  doi     = {10.1119/1.1491311}
}

@article{Goldader2010,
  author  = {Goldader, Jeffrey D. and Choi, Seulah},
  title   = {An Inexpensive Cosmic Ray Detector for the Classroom},
  journal = {The Physics Teacher},
  volume  = {48},
  pages   = {594--597},
  year    = {2010}
}

@article{Goldman2020,
  author  = {Goldman, Jesse and McNichols, Andrew and Pipes, Robert},
  title   = {Cosmic Ray Muons on the Slopes of Mauna Kea},
  journal = {The Physics Teacher},
  volume  = {58},
  pages   = {38--41},
  year    = {2020}
}

@misc{PicoMuonStore,
  author       = {UK Radio Astronomy Association},
  title        = {PicoMuon},
  howpublished= {\url{https://ukraa.com/store/categories/cosmic-rays/picomuon}},
  note = {Accessed March 13, 2026}
}

@misc{PicoMuonGitHub,
  author = {UKRAA},
  title = {PicoMuon GitHub Repository},
  howpublished = {\url{https://github.com/your-repo/PicoMuon}},
  year = {2024},
  note = {Accessed: 2024-06-01}
}

@article{Brun1997,
  title = {ROOT — An object-oriented data analysis framework},
  journal = {Nuclear Instruments and Methods in Physics Research Section A: Accelerators, Spectrometers, Detectors and Associated Equipment},
  volume = {389},
  number = {1–2},
  pages = {81--86},
  year = {1997},
  issn = {0168-9002},
  doi = {https://doi.org},
  author = {Rene Brun and Fons Rademakers}
}

@article{Rabosky2025,
  author  = {Rabosky, Kristin and Armstrong, John and Johnston, Adam},
  title   = {A CURE (Course-Based Undergraduate Research) for Advanced Physics Lab},
  journal = {The Physics Teacher},
  volume  = {63},
  pages   = {53--55},
  year    = {2025}
}

@article{https://doi.org/10.1029/2005SW000204,
author = {Kuwabara, T. and Bieber, J. W. and Clem, J. and Evenson, P. and Pyle, R. and Munakata, K. and Yasue, S. and Kato, C. and Akahane, S. and Koyama, M. and Fujii, Z. and Duldig, M. L. and Humble, J. E. and Silva, M. R. and Trivedi, N. B. and Gonzalez, W. D. and Schuch, N. J.},
title = {Real-time cosmic ray monitoring system for space weather},
journal = {Space Weather},
volume = {4},
number = {8},
pages = {},
doi = {https://doi.org/10.1029/2005SW000204},
url ={https://agupubs.onlinelibrary.wiley.com/doi/abs/10.1029/2005SW000204},
eprint ={https://agupubs.onlinelibrary.wiley.com/doi/pdf/10.1029/2005SW000204},
year = {2006}
}

@book{Grieder2001,
    author = {Peter K. F. Grieder},
    title = {Cosmic Rays at Earth},
    publisher = {Elsevier},
    year = {2001}
}

@phdthesis{Skwarnicki:1986xj,
    author = {Skwarnicki, Tomasz},
    title = {A study of the radiative CASCADE transitions between the Upsilon-Prime and Upsilon resonances},
    reportNumber = {DESY-F31-86-02},
    school = {Cracow, INP},
    year = {1986}
}


\end{document}